\documentclass[twocolumn]{aastex701}
\usepackage{booktabs}

\usepackage{amsmath}
\usepackage{amssymb}

\hypersetup{
  colorlinks,
  linkcolor={blue!88!black!80},
  citecolor={blue!88!black!80},
  urlcolor={blue!88!black!80}}

\begin{document}


\title{Dynamical Friction of Binary Pulsars in Globular Clusters}

\author[0000-0003-2259-3655]{Yi Xie} 
\affiliation{School of Science, Jimei University,185 Yinjiang Rd., Xiamen 361021, Fujian Province, China}
\email[show]{xieyi@jmu.edu.cn} 

\author[0009-0008-5106-4676]{Lichun Wang} 
\affiliation{School of Science, Jimei University,185 Yinjiang Rd., Xiamen 361021, Fujian Province, China}
\email[]{wanglc@jmu.edu.cn}  



\begin{abstract}

We study dynamical friction (DF) exerted by the stellar background on binary pulsars in globular clusters (GCs) and estimate its contribution to the orbital-period derivative, $\dot{P}_b$. Within an initially circular-orbit approximation, DF induces phase-dependent orbital perturbations, from which we extract the secular evolution through orbital averaging. Comparing the characteristic magnitudes of the relevant contributions suggests that gravitational radiation is generally important at ultrashort periods ($P_b \lesssim 1\,{\rm d}$), whereas DF may become significant at longer periods ($P_b \gtrsim 1\,{\rm d}$), depending on the binary and cluster parameters. The predicted DF contribution decreases with distance from the cluster centre, while cluster-potential acceleration can be substantially enhanced by a central intermediate-mass black hole (IMBH). Comparison with Terzan~5 timing measurements indicates that, within the adopted model, large positive orbital-period derivatives in low-eccentricity binaries favour a positive cluster-potential acceleration contribution. A central IMBH or a centrally concentrated population of stellar-mass compact remnants may enhance this contribution, although comparisons of individual magnitudes alone cannot uniquely establish either interpretation. For longer-period systems, DF may contribute appreciably alongside cluster-potential acceleration, with their relative importance depending on position and the central mass distribution. These results suggest that DF may contribute to $\dot{P}_b$ at an observationally significant level under the adopted assumptions. Its detectability and implications for cluster structure remain subject to uncertainties associated with cross-wake interactions and require a joint analysis of the signed contributions.

\end{abstract}




\section{Introduction} 

Dynamical friction (DF) is the gravitational drag experienced by a massive object moving through a background of lighter particles, caused by the formation of a trailing density wake. The classical treatment was developed by Chandrasekhar \citep{1943ApJ....97..255C} and has since become a standard ingredient in stellar dynamics and the evolution of bound systems in collisional environments \citep{1987gady.book.....B}. In dense globular clusters (GCs), where stellar number densities are very high, DF can affect the motion of compact objects such as pulsars over secular timescales \citep{2023Ap&SS.368...51X}.

Binary pulsars in GCs are extremely precise probes of dynamics, because pulsar timing allows us to measure their orbits and how those orbits change over time with remarkable accuracy \citep{2012hpa..book.....L}. In particular, the orbital period derivative $\dot{P}_b$ is routinely measured and is commonly interpreted in terms of intrinsic mechanisms (e.g., gravitational-wave damping) and line-of-sight accelerations in the cluster potential \citep{1964PhRv..136.1224P,1992RSPTA.341...39P}. However, a GC is not only a smooth potential, it is also a granular stellar background. The associated DF is therefore an environmental contribution that can, in principle, bias or contaminate the interpretation of observed $\dot{P}_b$, especially in massive and compact systems such as Terzan~5, which hosts a large population of millisecond pulsars \citep{2005Sci...307..892R}.

In this work, we investigate the DF exerted by the stellar background in GCs on binary pulsars. We adopt the binary-DF framework developed in \cite{2015PhRvD..92l3530P}, which treats the perturbative forces on both binary components and their contributions to the secular orbital-period derivative, including centre-of-mass and inclination effects. Whereas \cite{2023Ap&SS.368...51X} examined stellar DF in GCs through the spin timing of individual pulsars, we apply this framework and the cluster-specific spatial and dynamical model to the orbital evolution of binary pulsars in GCs. We compare the predicted DF contribution, $\dot{P}_b^{\rm DF}$, with other intrinsic and environmental contributions to the observed orbital-period derivative, $\dot{P}_b^{\rm obs}$, and with available timing measurements to identify the parameter regimes in which DF may be observationally relevant.  Section 2 presents the DF model and its perturbations on binary orbital dynamics. Section 3 describes the other environmental and intrinsic contributions to $\dot P_b^{\rm obs}$. Section 4 shows the numerical results of DF induced $\dot{P}_b^{\rm DF}$, and the comparison with other contributions, and confronts the results with observational timing data. Finally, Section 5 discusses the underlying assumptions and then summarizes the main results.

\section{The Dynamical Friction Model}

We consider a binary system composed of two compact stars, e.g., a neutron star and a white dwarf, embedded in the dense stellar background in a GC. Before applying the Chandrasekhar DF formula to the binary pulsar system in the GC environments, we first outline the fundamental assumptions underlying the formalism:
(i) The background medium is collisionless.
(ii)  The cumulative effect of many weak scatterings is more important than strong single encounters.
(iii) The background stellar distribution is locally homogeneous and isotropic over the scale of the encounter.
(iv)  Maxwellian velocity distribution for background stars.
(v) The two binary components' wakes can be treated independently; cross-wake interactions (interaction of one component with its companion's wake) are assumed to constitute secondary corrections that do not substantially affect the estimates for the leading-order dynamics.
The physical rationality of these simplifying assumptions will be briefly discussed in Section 5.

Let the masses of the components be $m_1$ and $m_2$, with total mass $M = m_1 + m_2$ and reduced mass $\mu = m_1 m_2 / M$. In the center-of-mass frame, neglecting relativistic effects, the equations of motion of the binary including gravitational drag from cluster stars are
\begin{equation}
m_i \ddot{\mathbf{r}}_i = G m_1 m_2 \frac{\mathbf{r}_j - \mathbf{r}_i}{|\mathbf{r}_j - \mathbf{r}_i|^3} + \mathbf{F}^{\rm DF}_i, \quad i,j = 1,2, \ i \neq j,
\label{eq:binary_motion_cluster}
\end{equation}
where $\mathbf{r}_i$ is the position of mass $m_i$ relative to the cluster center,  and $\mathbf{F}^{\rm DF}_i$ is the DF exerted by the stellar background. 

DF arises from the gravitational wake created by each star as it moves through the background, which in turn exerts a drag force on the moving object. For a star moving through a homogeneous Maxwellian stellar distribution with density $\rho_\star$ and velocity dispersion $\sigma$, the friction is \citep{1943ApJ....97..255C,1949RvMP...21..383C,1987gady.book.....B}
\begin{equation}
\mathbf{F}^{\rm DF}_i = - 4 \pi G^2 m_i^2 \rho_\star \frac{\mathbf{\tilde{v}}_i}{\tilde{v}_i^3} \ln \Lambda
\left[ {\rm erf}(X_i) - \frac{2 X_i}{\sqrt{\pi}} e^{-X_i^2} \right],
\label{eq:chandra_cluster}
\end{equation}
where $\mathbf{\tilde{v}}_i = \dot{\mathbf{r}}_i + \mathbf{v}_c$ is the velocity of the $i$-th component relative to the stellar background (including $\mathbf{v}_c$, the barycentric velocity of the binary with respect to the stellar background in the GC),  $X_i = \tilde{v}_i / (\sqrt{2}\sigma)$, and $\ln \Lambda=\ln (b_{\text{max}}/b_{\text{min}})$ is the Coulomb logarithm which accounts for the range of impact parameters in the stellar encounters,  $b_{\text{max}}$ is the characteristic size of the medium, while $b_{\text{min}}$ is the minimum impact parameter. Stars exceeding velocity $\tilde{v}_i$ make no contribution to the drag force; only slower-moving stars participate in the DF \citep{2007AmJPh..75..139A}. 

\subsection{Center-of-Mass and Relative Motion}

Following \cite{2015PhRvD..92l3530P}, we define the center-of-mass position vector $\mathbf{R} = (m_1 \mathbf{r}_1 + m_2 \mathbf{r}_2)/M$ (with $M=m_1+m_2$) and the relative vector $\mathbf{r} = \mathbf{r}_2 - \mathbf{r}_1$, then we rewrite the friction as
\begin{equation}
\mathbf{F}^{\rm DF}_i = - A b_i \frac{m_i^2}{M} \mathbf{\tilde{v}}_i,
\end{equation}
where $A = 4 \pi G^2 \rho_\star M \ln \Lambda$, and
\begin{equation}
b_i = \frac{1}{\tilde{v}_i^3} \left[ {\rm erf}(X_i) - \frac{2 X_i}{\sqrt{\pi}} e^{-X_i^2} \right],
\end{equation}
so that the equations of motion reduce to
\begin{align}
\dot{\mathbf{v}} &= - \frac{G M}{r^3} \mathbf{r} + a_1 \eta \mathbf{v} + a_2 (\mathbf{v}_c + \mathbf{V}), \\
\dot{\mathbf{V}} &= a_2 \eta \mathbf{v} + a_3 (\mathbf{v}_c + \mathbf{V}),
\end{align}
with $\mathbf{v} = \dot{\mathbf{r}}$, $\mathbf{V} = \dot{\mathbf{R}}$, $\eta = \mu / M$, and coefficients
\begin{equation}
a_1 = -A(b_1 + b_2), \quad 
\end{equation}
\begin{equation}
a_2 = \frac{A}{2} (b_1 \Delta_+ + b_2 \Delta_-), \quad
\end{equation}
\begin{equation}
a_3 = -\frac{A}{4} (b_1 \Delta_+^2 + b_2 \Delta_-^2),
\end{equation} 
Here, the variables are defined such that $\Delta_{\pm} = \Delta \pm 1$, with $\Delta = \sqrt{1 - 4\eta}$, where $\eta $ represents the ratio of the reduced mass $\mu$ to the total mass. 

\subsection{Perturbative Treatment and Orbital Corrections}
\label{Perturbative}

Assuming an initially circular orbit of radius $r_0$ and angular velocity $\Omega_0 = \sqrt{G M / r_0^3}$, we treat the DF terms perturbatively, since the magnitude of DF is much smaller than the Newtonian gravitational force between the binary components. The osculating orbit formalism gives first-order corrections \citep{2014grav.book.....P,2015PhRvD..92l3530P}:
\begin{align}
\dot{a} &= \frac{2 r_0^{3/2}}{\sqrt{G M}} S(t), \\
\dot{e} &= \sqrt{\frac{r_0}{G M}} [R(t) \sin (\Omega_0 t) + 2 S(t) \cos (\Omega_0 t)], \\
\dot{\iota} &= \sqrt{\frac{r_0}{G M}} W(t) \cos(\Omega_0 t + \omega), \\
\dot{\Omega} &= \frac{1}{\sin \iota} \sqrt{\frac{r_0}{G M}} W(t) \sin(\Omega_0 t + \omega),
\end{align}
where $a, e, \iota, \Omega, \omega$ are the semi-major axis, the eccentricity, the inclination, the longitude of the ascending node, and the argument of pericenter, respectively. The source terms are
\begin{align}
R(t) &= a_2 \mathbf{n} \cdot \mathbf{v}_c = a_2 v_c \sin \beta \cos (\Omega_0 t - \alpha), \\
S(t) &= a_1 \eta \boldsymbol{\lambda} \cdot \mathbf{v} + a_2 \boldsymbol{\lambda} \cdot \mathbf{v}_c \\
&= a_1 \eta v - a_2 v_c \sin \beta \sin (\Omega_0 t - \alpha), \\
W(t) &= a_2 \mathbf{e}_z \cdot \mathbf{v}_c = a_2 v_c \cos \beta,
\end{align}
where $\alpha$ and $\beta$ are the azimuthal and polar angles, respectively. With orbital basis vectors $\mathbf{n} = (\cos \Omega_0 t, \sin \Omega_0 t, 0)$, $\boldsymbol{\lambda} = (-\sin \Omega_0 t, \cos \Omega_0 t, 0)$, and $\mathbf{e}_z = (0,0,1)$. $\mathbf{n}, \boldsymbol{\lambda}, \mathbf{e}_z$ form an orthonormal triad in the orbital plane, with $\mathbf{e}_z$ perpendicular to the plane. These relations allow one to compute the secular and periodic modifications of the orbital elements induced by the cluster stellar background.

\subsection{Orbital Period Variation}

From the osculating orbit result, the time derivative of the orbital period in the quasi-adiabatic approximation is \citep{2018PDU....19....1C}
\begin{equation}
\dot{P}^{\rm DF}_b(t) = 3 P_b [a_1 \eta - a_2 \Gamma \sin \beta \sin (\Omega_0 t - \alpha)], 
\label{eq:period_change}
\end{equation}
where $P_b=2\pi/\Omega_0$ is the period of the orbit, $ \Gamma = v_c/v$, and $v$ is the relative speed of the binary members. 

\subsection{The Coulomb Logarithm And Impact Parameters}

The Coulomb logarithm $\ln \Lambda = \ln(b_{\mathrm{max}} / b_{\mathrm{min}})$ requires careful specification of both the maximum and minimum impact parameters characterising the gravitational encounters. The minimum impact parameter $b_{\mathrm{min}}$ corresponds to the distance of closest approach that results in a $90^{\circ}$ deflection. For a compact binary system interacting with field stars, this scale is set by the gravitational focusing radius \footnote{See Appendix~\ref{app:different prescriptions} for a discussion of the Coulomb logarithm under different prescriptions for $b_{\min}$.}:

\begin{equation}
b_{\mathrm{min}} = \frac{G M}{v_{\mathrm{c}}^{2}}.
\label{eq:bmin_def}
\end{equation}
Although Eq.~\eqref{eq:chandra_cluster} evaluates the DF force using each component's relative velocity, we approximate only the minimum impact parameter as Eq.~\eqref{eq:bmin_def}, using the total binary mass $M$ and the binary's center-of-mass speed $v_c$. This approximation is justified when $b_{\min}\gg a$, so that background stars near the lower impact-parameter cutoff cannot resolve the binary and scatter from it as a whole \footnote{See Appendix~\ref{app:cutoff_validity} for an assessment of the validity of the $b_{\min}=GM/v_c^2$ prescription based on the scale separation $b_{\min}/a$.}; the component-wise relative velocities in Eq.~\eqref{eq:chandra_cluster} are otherwise retained.

The maximum impact parameter $b_{\rm max}$ is chosen as the local homogeneity scale, beyond which density gradients in the stellar distribution become significant. This choice follows naturally from the assumptions of Chandrasekhar's DF formalism, which requires the background to be locally homogeneous and isotropic over the scale of gravitational encounters \citep{1943ApJ....97..255C,1987gady.book.....B}. Following the analysis of \cite{2011MNRAS.411..653J}, we adopt a spatially varying $b_{\mathrm{max}}$ based on the local gradient of the stellar density:
\begin{equation}
b_{\mathrm{max}} = \frac{\rho_{\star}}{|\nabla \rho_{\star}|}.
\label{eq:bmax_local}
\end{equation}
This choice is particularly important in the inner regions of GCs, where the density profile steepens considerably, and in the vicinity of a central black hole where the gravitational potential varies rapidly. Using the local density gradient improves the applicability of Chandrasekhar's formalism in inhomogeneous environments, though the local homogeneity assumption remains implicit.

\subsection{Stellar Density Distribution In The GC}

For the spatial distribution of background stars in a GC that does not contain a central black hole, we employ the empirical King model \citep{1962AJ.....67..471K}. This model has been extensively validated against observational data and provides an excellent description of the surface brightness profiles of GCs:

\begin{equation}
\rho_{\star}(r) = \rho_{\mathrm{c}} \left[ 1 + \left( \frac{r}{r_{\mathrm{c}}} \right)^{2} \right]^{-3/2},
\label{eq:king_density}
\end{equation}
where $\rho_{\mathrm{c}}$ denotes the central mass density, $r_{\mathrm{c}}$ is the core radius within which the density remains approximately constant, and $r$ measures the distance from the cluster centre. This profile successfully reproduces the observed morphology of GCs, featuring a flat core region surrounded by a gradually declining envelope.

\subsection{Effect Of An Intermediate-mass Black Hole}

When an intermediate-mass black hole (IMBH) resides at the exact centre of a GC, it profoundly modifies the spatial distribution of stars in its immediate vicinity. The black hole's gravitational influence extends out to a characteristic radius $r_{\rm infl}$, commonly referred to as the influence radius. For black 
hole masses smaller than the core mass, it is determined by equating the black hole's circular velocity with the core velocity dispersion, which gives  \citep{2004ApJ...613.1133B}:
\begin{equation}
r_{\rm infl} = \frac{3 M_{\mathrm{BH}}}{8 \pi \rho_{\mathrm{c}} r_{\mathrm{c}}^{2}},
\label{eq:influence_radius_imbh}
\end{equation}
where $M_{\rm BH}$  ($M_{\rm BH}=m_{\rm BH} \, M_{\odot}$) is the mass of an IMBH.  Inside this influence radius, the gravitational potential is dominated by the black hole, leading to a substantial rearrangement of the stellar distribution. For more massive black holes, an additional upper-limit criterion applies, requiring that the enclosed stellar mass within this radius does not exceed the black hole mass itself. Collisional $N$-body simulations of GCs harbouring central black holes have demonstrated that the density profile develops a characteristic power-law cusp \citep{2004ApJ...613.1143B}:

\begin{equation}
\rho_{\text{BH}}(r)\propto r^{-\gamma}, \qquad \text{for } r \leq r_{\rm infl},
\label{eq:cusp_profile}
\end{equation}
with the power-law index determined to be $\gamma = 1.55$ from detailed numerical experiments. Beyond the influence radius, for $r > r_{\rm infl}$, the density profile smoothly merges with the King model described by Eq.~\eqref{eq:king_density}. This composite density description provides a realistic representation of the stellar background in GCs that potentially host a central IMBH, enabling accurate computation of the DF force acting on pulsar binaries at various positions within the cluster.

The cusp profile of Eq.~\eqref{eq:cusp_profile} is normalized by matching it to the outer King profile at the influence radius,
\begin{equation}
\rho_{\rm BH}(r_{\rm infl})=\rho_{\star}(r_{\rm infl}),
\label{eq:cusp_matching}
\end{equation}
so that no additional free parameter is introduced. Combining Eqs.~\eqref{eq:king_density}--\eqref{eq:cusp_matching}, the composite stellar density adopted throughout this work is
\begin{equation}
\rho(r)=
\begin{cases}
\rho_{\star}(r_{\rm infl})\left(\dfrac{r}{r_{\rm infl}}\right)^{-\gamma},
& r\le r_{\rm infl},\\[6pt]
\rho_{\star}(r),
& r>r_{\rm infl},
\end{cases}
\label{eq:composite_density}
\end{equation}
with $\gamma=1.55$ and $\rho_{\star}$ given by Eq.~\eqref{eq:king_density}. This profile is continuous at $r=r_{\rm infl}$, matches the King model in the
outer region, and is the form implemented in our numerical treatment of the DF force.

\section{Other Environmental and Intrinsic Contributions to $\dot{P}_b$}

The observed orbital-period derivative, $\dot{P}_{b}^{\rm obs}$, encodes contributions from multiple physical channels:
\begin{equation}
\dot{P}_{b}^{\rm obs} \;=\; \dot{P}_{b}^{\rm GW} + \dot{P}_{b}^{\rm GC}+ \dot{P}_{b}^{\rm DF}  + \dot{P}_{b}^{\rm cm} + \dot{P}_{b}^{\iota} + \dot{P}_{b}^{\rm Shk},
\end{equation}
where $\dot{P}_{b}^{\rm GW}$ is the quadrupolar gravitational wave (GW) damping term,  $\dot{P}_{b}^{\rm GC}$  is the line-of-sight acceleration effect induced by the GC potential acting on the pulsar system, $\dot{P}_{b}^{\rm DF}$ is the secular change arising from DF exerted by the surrounding collisionless stellar background, $\dot{P}_{b}^{\rm cm}$ accounts for the line-of-sight acceleration of the binary centre of mass, also resulting from DF, $\dot{P}_{b}^{\iota}$ arises from the time variation of the orbital inclination angle, which is likewise driven by DF, and the last term $\dot{P}_{b}^{\rm Shk}$ is the Shklovskii effect, which is due to the transverse proper motion of the system.

Among the various contributions to the observed orbital-period decay, the emission of quadrupolar gravitational radiation provides a well-understood secular mechanism, particularly significant in compact binaries with short orbital periods. According to the Peters formula \citep{1964PhRv..136.1224P,2012hpa..book.....L}, the associated rate of orbital-period change for a binary system with eccentricity $e$ is given by
\begin{equation}
\dot{P}_{b}^{\rm GW} = -\frac{192\pi}{5}\,(\frac{G}{c^3})^{5/3}\,
(\frac{P_b}{2\pi})^{-5/3}\,\mu M^{2/3}\,
\frac{1 + \frac{73}{24}e^2 + \frac{37}{96}e^4}{(1 - e^2)^{7/2}}.
\end{equation}
This term is negative definite, indicating a monotonic shrinking of the orbit.

To evaluate the secular change of the orbital period in a binary pulsar induced by the line-of-sight projection of the cluster's internal gravitational field, we consider the total enclosed mass within a sphere of radius $r'$ centred on the cluster core. This mass comprises three components: the central IMBH (if present), the stellar population within the influence radius of that object, and the extended King-type background. The radial gravitational acceleration at the position of the binary is then \citep{2021RAA....21..270W,2024MNRAS.527.7743X}
\begin{equation}
a(r') = \frac{4\pi G}{{r'}^{2}}\times
\begin{cases}
\displaystyle
[\frac{M_{\rm BH}}{4\pi}
+ \int_{0}^{r'} \rho_{\rm BH}(\tilde{r})\, \tilde{r}^{2}\, d\tilde{r}],
~~ r' \le r_{\rm infl}, \\
\displaystyle
[\frac{M_{\rm BH}}{4\pi}
+ \int_{0}^{r_{\rm infl}} \rho_{\rm BH}(\tilde{r})\, \tilde{r}^{2}\, d\tilde{r}\\
~~~~~~~~~~+ \int_{r_{\rm infl}}^{r'} \rho_{\star}(\tilde{r})\, \tilde{r}^{2}\, d\tilde{r}],
~~ r' > r_{\rm infl}.
\end{cases}
\label{eq:accel_piecewise}
\end{equation}
The line-of-sight acceleration $a_{l}$ is obtained by multiplying the radial acceleration $a(r')$ by the geometric factor $l/r'$, where $l$ is the distance of the binary from the plane of the sky passing through the cluster centre. The projected angular separation between the pulsar and the centre of gravity of the cluster, when mapped onto the plane of the sky, is denoted by $R_{\perp}$. Here, the subscript specifies the component perpendicular to the line of sight. For a binary with orbital period $P_{b}$, the corresponding rate of change of the orbital period induced by this line-of-sight acceleration is given by
\begin{equation}
\dot{P}_{b}^{\rm GC} =P_{b}\,\frac{a_{l}}{c},
\end{equation}
This formulation provides a direct link between the observed orbital-period derivative of a binary pulsar and the underlying mass distribution of the GC, including any central dark component.

The centre-of-mass acceleration term, $\dot{P}_{b}^{\rm cm}$, follows from the time derivative of the line-of-sight component of $\mathbf{V}$, the centre-of-mass velocity. To first order in the perturbing force \citep{2015PhRvD..92l3530P}, we have
\begin{equation}
\begin{split}
 \dot{P}_{b}^{\rm cm}(t) \;=\;\frac{ v\,P_b}{c} \Bigl\{ a_2\,\eta\,\sin\iota\,\cos(\Omega_0 t + \omega) \;+ \\
 \; a_3\,\Gamma\,\bigl[ \cos\iota\,\cos\beta \;+\; \sin\iota\,\sin\beta\,\sin(\alpha+\omega) \bigr] \Bigr\},
\end{split}
\end{equation}
where $\iota$ is the angle between the orbital angular-momentum vector and the line of sight, with $\iota=0$ for a face-on orbit and $\iota=\pi/2$ for an edge-on orbit, and $\omega$ is the longitude of pericentre. Likewise, the variation of the inclination induces \citep{2015PhRvD..92l3530P}
\begin{equation}
\dot{P}_{b}^{\iota}(t) \;=\; \frac{3}{2}\, a_2\,\Gamma\,P_b\,\tan\iota\,\cos\beta\,\cos(\Omega_0 t + \omega),
\end{equation}
which vanishes when the orbit is face-on ($\iota=0$) or when the barycentric velocity of the binary $ \mathbf{v}_c$ is parallel to the orbital plane ($\beta=\pi/2$). In the following calculations (see Fig.~\ref{fig:3}), we will show the contributions of $ \dot{P}_{b}^{\rm cm}(t)$ and $\dot{P}_{b}^{\iota}(t)$ are typically subdominant and can be neglected.

The apparent acceleration arising from the Shklovskii effect \citep{1970SvA....13..562S}, which is caused by the transverse proper motion of a pulsar system relative to the observer, can be evaluated using the standard relation \citep{2017ApJ...845..148P}. For a source located at a distance $d$ from the Sun, this kinematic contribution to the line-of-sight acceleration takes the form
\begin{equation}
a_{s} \simeq 5.0 \times10^{-12}
      \left(\frac{d}{6.9\ \mathrm{kpc}}\right)
      \left(\frac{\mu_{T}}{\mathrm{mas\,yr^{-1}}}\right)^2
      \mathrm{m\,s^{-2}},
\end{equation}
where $\mu_{T}$ denotes the total proper motion. For a GC in the inner Galaxy, such as Terzan~5, the proper motion can be approximated from the Galactic rotation curve. Assuming a flat rotation model with circular speed $\Theta_{0}$ at the Solar circle, the transverse motion of the cluster, projected on the sky, is given by
\begin{equation}
\mu_{T} \simeq 7.3  \left(\frac{\Theta_{0}}{240\ \mathrm{km\,s^{-1}}}\right) \left(\frac{6.9\ \mathrm{kpc}}{d}\right) \mathrm{mas\,yr^{-1}}.
\end{equation}
This estimate assumes that the cluster's tangential motion is dominated by the Galactic rotation, which is a reasonable approximation for bulge clusters with small peculiar velocities. Using $\dot{P}_{b}^{\mathrm{Shk}}/P_{b}=\mu_{T}^{2}d/c$ \citep{1970SvA....13..562S,2021MNRAS.507.2137R}, and the fiducial values and assuming $P=10$ day,  we obtain $\dot{P}_{b}^{\rm Shk} \simeq 7.7\times 10^{-13}$. The Shklovskii correction is more than an order of magnitude smaller than both the contribution from the cluster's gravitational potential and that from DF (see Fig.~\ref{fig:3}), and is therefore negligible for the purposes of our analysis.

Neglecting these subdominant terms, the observed orbital-period derivative can be approximated as
\begin{equation}
\dot{P}_{b}^{\rm obs} \;\simeq\; \dot{P}_{b}^{\rm GW} + \dot{P}_{b}^{\rm GC} + \dot{P}_{b}^{\rm DF}.
\label{eq:Pbtabr}
\end{equation}
This simplified form captures the three primary physical mechanisms that govern the secular orbital evolution of a binary pulsar in a GC: GW radiation, the cluster gravitational potential, and DF from the background stellar population.

To facilitate a direct comparison with observational data, it is essential to extract the long-term secular trend from the instantaneous orbital evolution, because current pulsar timing measurements typically constrain changes accumulated over many binary orbits rather than variations within a single orbit. For any time-dependent quantity $X(t)$, the relevant observable is its average over a complete orbital period,
\begin{equation}
\langle X \rangle \;\equiv\; \frac{1}{P_b} \int_{0}^{P_b} X(t)\, dt,
\end{equation}
Applying this averaging operator to the instantaneous rate of change of the orbital period induced by DF eliminates all oscillatory components that vanish over a full revolution, leaving only the net secular contribution that is directly comparable with timing observations. In the subsequent analysis, we drop the explicit averaging brackets for notational simplicity; all variables are understood to be orbit-averaged over one binary period unless otherwise noted.\\

\section{Results}

\begin{figure}
\centering
\includegraphics[width=0.95\columnwidth]{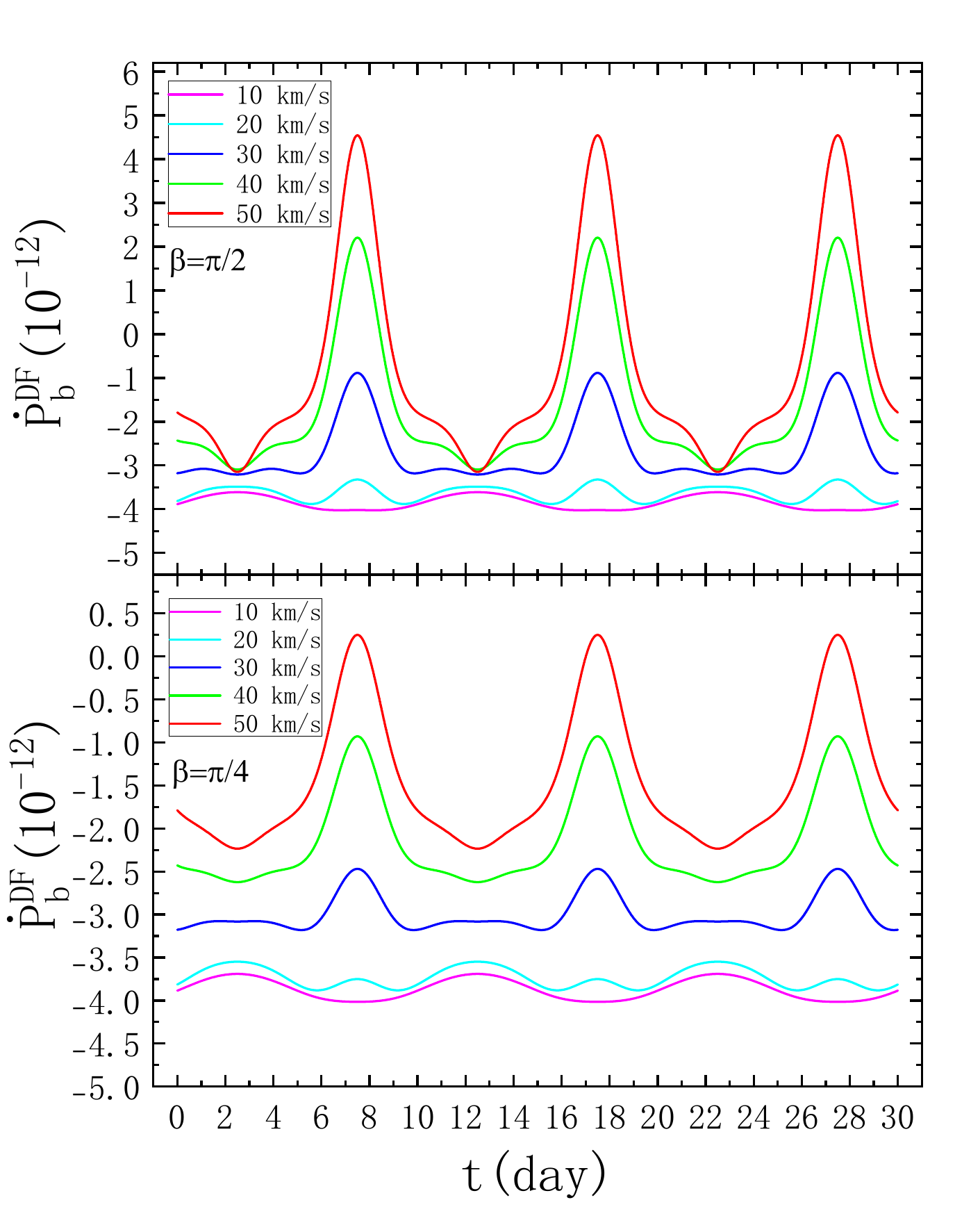}
\caption{Time evolution of instantaneous $\dot{P}_b^{\rm DF}$ due to the effects of DF for a binary pulsar in Terzan 5, with masses $m_1=1.4\, M_{\odot}$ and $m_2=0.5\, M_{\odot}$. The upper panel is for $\beta = \pi/2$, and the lower panel corresponds to $\beta = \pi/4$. Different colored curves represent the cases for distinct values of $v_c$. In the calculations, the orbital period $P_b=10\,\rm{day}$, the distance $r’=1.0\,{\rm pc}$, the velocity dispersion $\sigma=20~{\rm km/s}$, $\alpha=0$, and the central IMBH mass $m_{\rm BH}=0$ are assumed.}\label{fig:1}
\end{figure}

The time derivative of the orbital period $\dot{P}_b^{\rm DF}$, resulting from the effect of DF, is provided by equation \ref{eq:period_change}. We first present some exact numerical results for $\dot{P}_b^{\rm DF}$.  The GC Terzan 5 is taken as the object for the subsequent numerical calculations, which hosts the largest known population of binary pulsar systems. For the cluster, the distance from the sun $d=6.9\,{\mathrm{kpc}}$, the core radius $r_c=0.32\,\mathrm{pc}$ and the central mass density $\rho_c=1.38\times 10^{5}\,M_\odot /\mathrm{pc}^3$ are adopted from \cite{1996AJ....112.1487H}.

In Fig. \ref{fig:1}, we show $\dot{P}_b^{\rm DF}$ (instantaneous values rather than orbit-averaged) for a binary pulsar system with component masses $m_1 = 1.4\, M_{\odot}$ and $m_2 = 0.5\, M_{\odot}$ (the typical masses of pulsar--white dwarf systems in GCs), embedded in the stellar environment of Terzan 5. Curves of different colours correspond to different center-of-mass velocities $v_c$ of the binary system relative to the cluster stars. As $v_c$ increases, the amplitude of $\dot{P}_b^{\rm DF}$ grows, reflecting the stronger DF effects experienced by the binary. The oscillatory behavior is due to the projection of the frictional force along the orbital motion. One can see that both the magnitude and temporal modulation of $\dot{P}_b^{\rm DF}$ are sensitive to the binary's motion within the stellar environment. Unfortunately, current pulsar timing measurements constrain the secular orbital decay averaged over many binary orbits, rather than instantaneous variations. The periodic oscillations predicted by the DF model are therefore not resolvable in the current data.

\begin{figure}
\centering
\includegraphics[width=0.95\columnwidth]{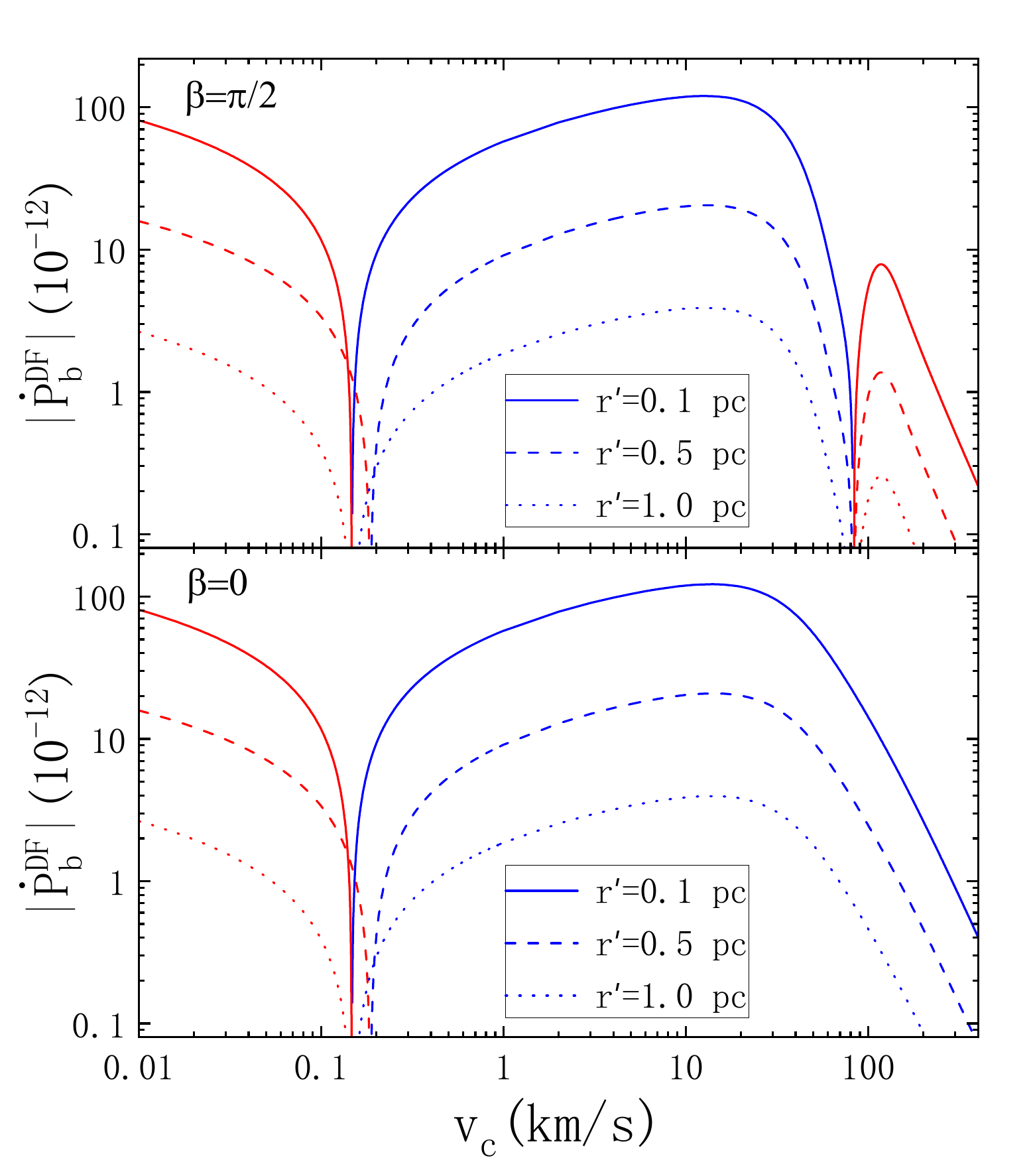}
\caption{The orbit-averaged (secular) values of $\dot{P}_b^{\rm DF}$ versus $v_c$. Top panel is for $\beta=\pi/2$, bottom panel $\beta=0$. Curves correspond to cluster radii $r’=0.1,\,0.5,\,1.0~\mathrm{pc}$ (solid/dashed/dotted). Red (blue)  curves denote $\dot{P}_b^{\rm DF}>0$ ($\dot{P}_b^{\rm DF}<0$). The red low-velocity branches, where \(\ln\Lambda \leq 0\), are unphysical extrapolations of the DF formula and are shown only for completeness; they are excluded from the adopted physical prediction (see Appendix~\ref{app:different prescriptions}). The velocity dispersion $\sigma=20~{\rm km/s}$, the orbital period $P_b=10\,\rm{day}$, $\alpha=0$, and the mass $m_{\rm BH}=0$ are assumed in the calculations.}\label{fig:2}
\end{figure}

Fig. \ref{fig:2} shows the secular values of $\dot{P}_b^{\rm DF}$ as a function of  $v_c$. The upper panel corresponds to $\beta = \pi/2$, and the lower panel $\beta = 0$. The different curves represent the results for the binary pulsar at different cluster radii, with solid, dashed, and dotted lines corresponding to $r’ = 0.1$, $ 0.5$, and $1.0\,\text{pc}$, respectively. Red curves indicate positive values of $\dot{P}_b^{\rm DF}$, while blue curves correspond to negative values. The results show that the value of $\dot{P}_b^{\rm DF}$ varies significantly with the cluster radius. The stellar density is higher in the inner region, where the DF effects become more significant. In the velocity range of greatest interest (\(1\)–\(60\,{\rm km\,s^{-1}}\)), which falls within the cluster escape velocity, \(\dot P_b^{\rm DF}\) is always negative. With $b_{\min}=GM/v_c^2$ and $b_{\max}$ set by the stellar-density scale length, $b_{\max}/b_{\min}$ can fall below unity at small $v_c$. A negative $\ln\Lambda$ does not reverse the drag; it only signals that the ordering $b_{\min}<b_{\max}$ underlying the Chandrasekhar derivation fails, so the DF force is evaluated only where $\ln\Lambda>0$. The formal positive DF contribution at very small velocities in Fig.~\ref{fig:2} lies in this excluded regime and is not a physical effect\footnote{See Appendix~\ref{app:threshold speed} for a discussion of the regime in which $b_{\min}<b_{\max}$ and an assessment of the sensitivity of our results to the adopted prescription for the minimum impact parameter $b_{\min}$.}. 

\begin{figure}
\centering
\includegraphics[width=1.0\columnwidth]{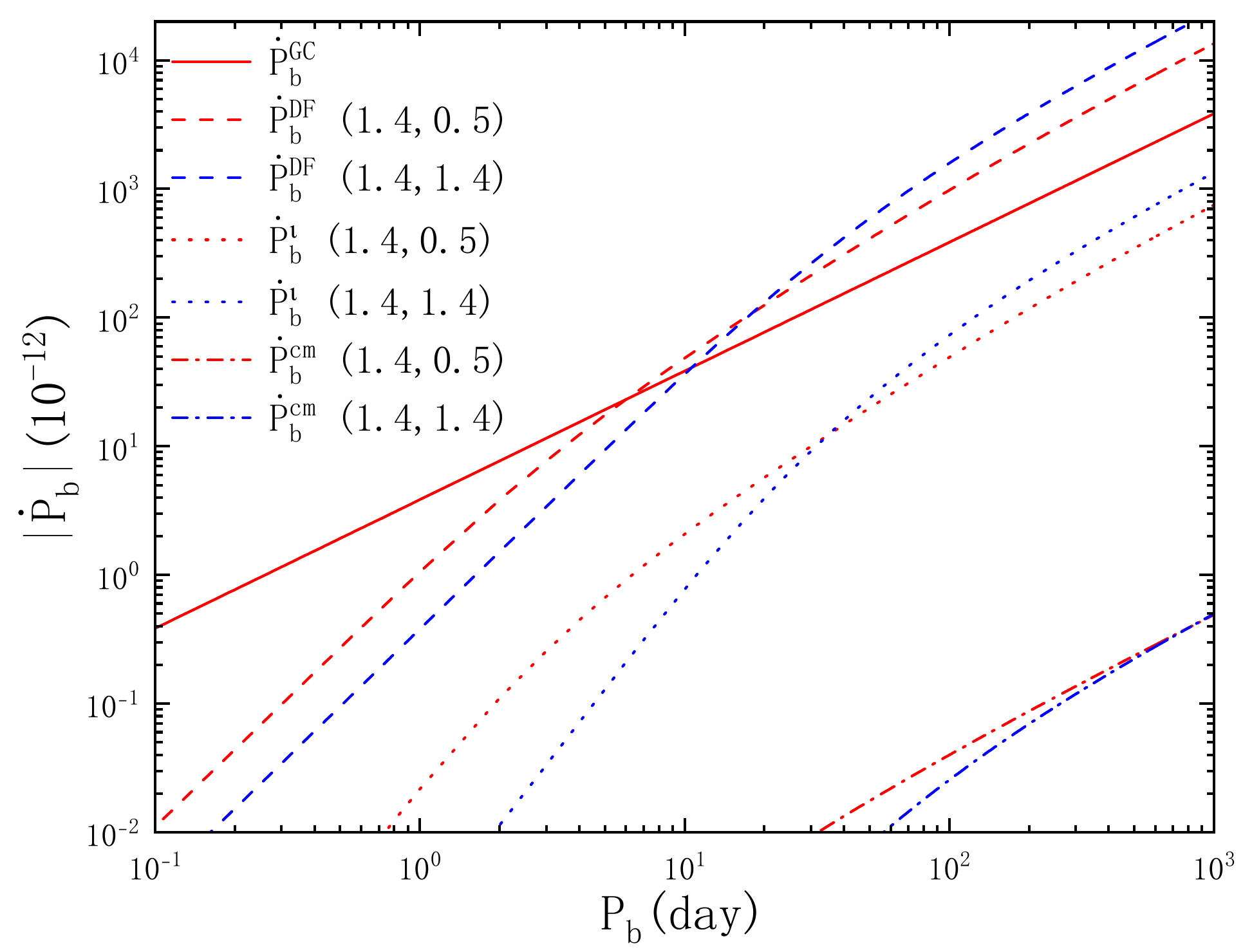}
\caption{Contributions to the orbital period derivative $\dot P_b$ as a function of binary orbital period $P_b$ (in days), for a pulsar--companion system with masses $(m_p, m_c) \,M_\odot$. Shown are the contributions to \(\dot P_b\) from/induced by the line-of-sight acceleration from the GC potential ($\dot P_b^{\rm GC}$, solid line), the secular change due to DF from the background stellar field ($\dot P_b^{\rm DF}$, dashed lines), the orbital inclination variation driven by DF ($\dot P_b^{\iota}$, dotted lines), and the centre-of-mass acceleration arising from DF ($\dot P_b^{\rm cm}$, dash-dot lines). The calculations are performed for Terzan\,5 adopting a background stellar velocity dispersion $\sigma = 20\ \mathrm{km\,s^{-1}}$, the binary center-of-mass speed $v_c=20\,\mathrm{km\,s^{-1}}$, $r’=0.3~\mathrm{pc}$, and angular parameters $\alpha = 0$ and $\beta = \pi/4$.}
\label{fig:3}
\end{figure}

Fig. \ref{fig:3} shows the contributions of various physical mechanisms to the orbital-period derivative $\dot{P}_b$ as a function of orbital period for a binary system with component masses $(m_p, m_c)\,M_\odot$ embedded in a GC environment. At short orbital periods ($P_b \lesssim 5\,{\rm d}$), the cluster-potential acceleration $\dot{P}_b^{\rm GC}$ (solid line) is the leading effect, while the direct DF contribution $\dot{P}_b^{\rm DF}$ (dashed lines) remains subdominant but non-negligible. For $P_b \gtrsim 5\,{\rm d}$, $\dot{P}_b^{\rm DF}$ emerges as the dominant contribution. The inclination-variation term $\dot{P}_b^{\iota}$ (dotted lines) remains one order of magnitude below $\dot{P}_b^{\rm DF}$ across the entire range, and $\dot{P}_b^{\rm cm}$ (dash-dot lines) can be safely neglected. These results demonstrate that the observed $\dot{P}_b^{\rm obs}$ in GC binaries is shaped by a hierarchy of processes as described by Eq. \eqref{eq:Pbtabr}:  cluster-potential effects and the DF contributions are all potentially measurable with current observational analyses. It is also noted that equal-mass binaries $(1.4, 1.4)\,M_\odot$ exhibit the similar qualitative behavior with $(1.4, 0.5)\,M_\odot$ binaries. Fig.~\ref{fig:3} compares environmental contributions with similar orbital-period dependence across different pulsar--companion combinations to identify negligible terms. Here, GW emission is not shown because it is intrinsic to the binary and follows a different dependence on \(P_b\).

\begin{figure}
\centering
\includegraphics[width=0.95\columnwidth]{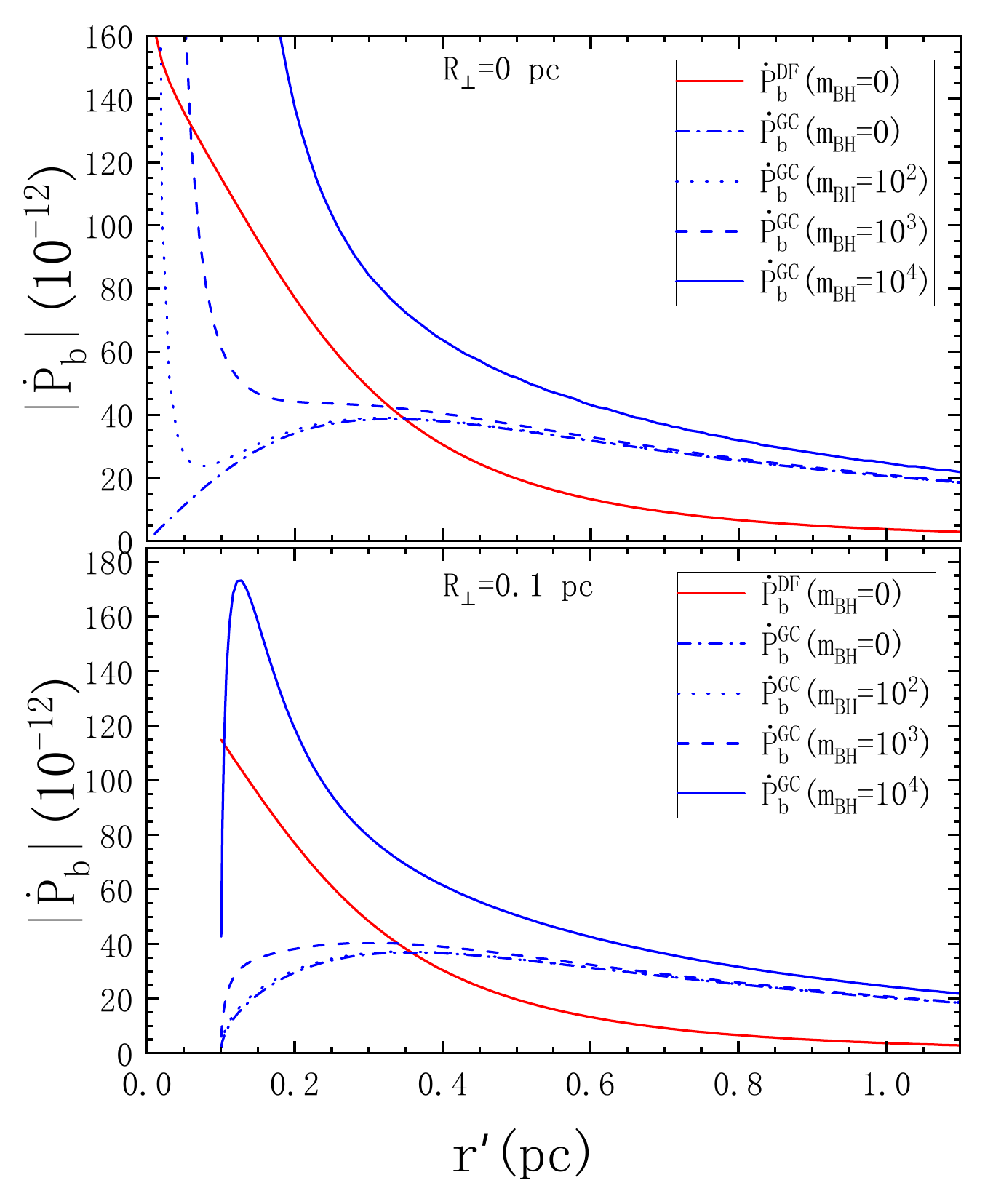}
\caption{Radial dependence of the DF contribution $\dot{P}_b^{\rm DF}$ and the cluster-potential-induced contribution $\dot{P}_b^{\rm GC}$ as a function of radius $r'$ from the cluster center, for a binary with $P_b = 10\,{\rm d}$, $(m_p, m_c) = (1.4, 0.5)$, $\sigma = 20\,{\rm km\,s}^{-1}$, $v_c=20\,\mathrm{km\,s^{-1}}$, $\alpha = 0$, and $\beta = \pi/4$. Upper panel: projected position at cluster center ($R_{\perp} = 0$). Lower panel: projected offset $R_{\perp} = 0.1\,{\rm pc}$. The $\dot{P}_b^{\rm GC}$ curves (blue) correspond to $m_{\rm BH} = 0, 10^2, 10^3, 10^4$ (dash-dotted, dotted, dashed, and solid lines, respectively). For $\dot{P}_b^{\rm DF}$ (red), we only show the case of $m_{\rm BH}=0$, and the other cases where $m_{\rm BH}\neq 0$ are not shown, since the differences among these cases emerge only at radii well within the influence radius $r_{\rm infl}\sim 0.08\, {\rm pc}$, while they yield identical results over most of the parameter space.}\label{fig:4}
\end{figure}

Fig. \ref{fig:4} presents the radial dependence of the DF contribution $\dot{P}_b^{\rm DF}$ and the cluster-potential-induced contribution $\dot{P}_b^{\rm GC}$, for binary systems with orbital period $P_b = 10~{\rm d}$ and component masses $(m_p, m_c) = (1.4, 0.5)$. The calculations assume a stellar velocity dispersion $\sigma = 20\,{\rm km\,s}^{-1}$, and binary orientation parameters $\alpha = 0$ and $\beta = \pi/4$. The upper panel corresponds to binaries located at the projected cluster center ($R_{\perp} = 0$), while the lower panel shows the case for binaries at a projected offset of $R_{\perp} = 0.1\,{\rm pc}$ from the center. In both panels, the DF term $\dot{P}_b^{\rm DF}$ (red solid line) exhibits a monotonic decline with increasing radius $r'$, reflecting the decrease in stellar density and the weakening efficiency of gravitational drag from the background stellar population.  In contrast, the cluster-potential acceleration $\dot{P}_b^{\rm GC}$ is plotted for several scenarios corresponding to different masses of a central IMBH: $m_{\rm BH} = 0$ (dash-dot line), $10^2$ (dotted line), $10^3$ (dashed line), and $10^4$ (blue solid line). In the upper panel ($R_{\perp} = 0$), $\dot{P}_b^{\rm GC}$ for the $m_{\rm BH} = 0$ case remains relatively constant across the plotted radial range, dominated by the smooth cluster potential. As the IMBH mass increases, $\dot{P}_b^{\rm GC}$ exhibits a pronounced enhancement at small radii in the IMBH-dominated inner regions. In the lower panel ($R_{\perp} = 0.1\,{\rm pc}$), where the binary is viewed at a projected offset from the cluster center, the overall behavior remains qualitatively similar, but the magnitude of $\dot{P}_b^{\rm GC}$ at small $r'$ is greatly reduced compared to the $R_{\perp} = 0$ case, reflecting influence of the geometric factor $l/r'$ of the line-of-sight acceleration when the binary is not directly aligned with the central mass concentration. Notably, for sufficiently massive IMBHs ( e.g. $m_{\rm BH} \sim 10^4$), the cluster-potential contribution $\dot{P}_b^{\rm GC}$ can significantly exceed $\dot{P}_b^{\rm DF}$ in the central regions. These results imply that the radial distribution and projected positions of binary pulsars within a GC, combined with constraints on $\dot{P}_b$, may serve as a powerful probe of both the cluster's stellar density profile and the potential presence and mass of a central IMBH.

\begin{figure}
\centering
\includegraphics[width=0.95\columnwidth]{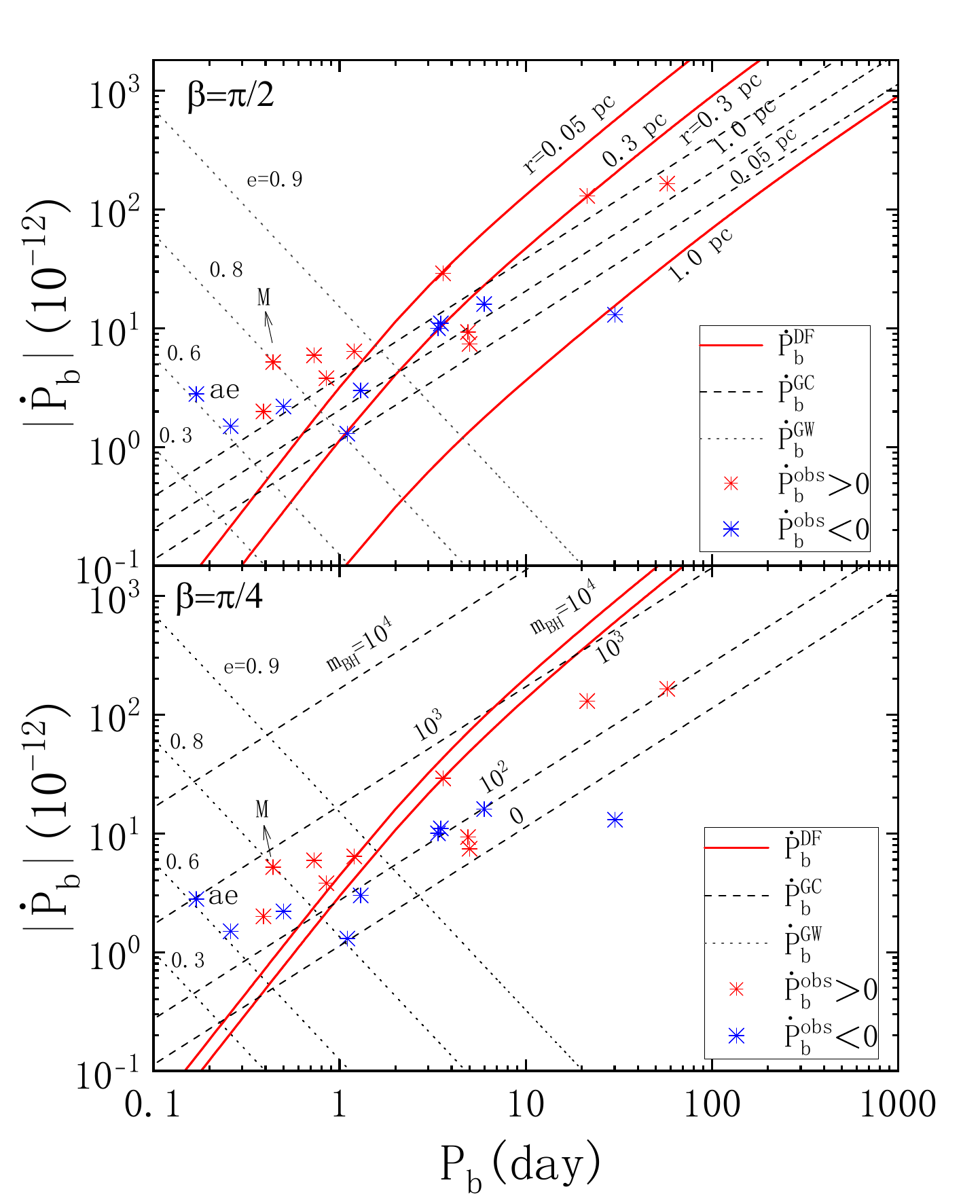}
\caption{Orbital-period dependence of various contributions to $\dot{P}_b$ compared with observational data (obs) for binaries with $(m_p, m_c) = (1.4, 0.5)$, $\sigma = 20\,{\rm km\,s}^{-1}$, $v_c=20\,\mathrm{km\,s^{-1}}$, $\alpha = 0$ and $R_{\perp}= 0$. Red and blue stars denote positive and negative values of $\dot{P}_b^{\rm obs}$, respectively. The theoretical curves are calculated using the fiducial parameters and are intended for illustrative comparison with the observational values listed in Table~\ref{tab:binary}, rather than as system-specific fits. Upper panel: $\beta = \pi/2$, showing $\dot{P}_b^{\rm GW}$ (dotted lines) for eccentricities $e = 0.3, 0.6, 0.8, 0.9$; $\dot{P}_b^{\rm DF}$ (solid lines)  and $\dot{P}_b^{\rm GC}$ (dashed lines) with $m_{\rm BH} = 0$ at radial distances $r'=0.05, 0.3, 1.0\,{\rm pc}$. Eccentricity enters only the GW contribution; the DF curves assume circular orbits. Lower panel: $\beta = \pi/4$, $r' = 0.05\,{\rm pc}$, comparing $\dot{P}_b^{\rm DF}$ and $\dot{P}_b^{\rm GC}$ for IMBH masses $m_{\rm BH} = 0, 10^2, 10^3, 10^4$. For $m_{\rm BH}=0$, $10^2$, and $10^3$, the model predicted $\dot{P}_{\rm B}^{\rm DF}$ nearly overlap and are thus not distinguishable in the plot. The symbols M and ae denote the pulsars J1748-2446M and J1748-2446ae, respectively. } \label{fig:5}
\end{figure}


Fig. \ref{fig:5} compares the orbital-period dependence of various contributions to $\dot{P}_b$ with observational data ($\dot{P}_b^{\rm obs}$) for binary systems with component masses $(m_p, m_c) = (1.4, 0.5)$, and assuming $\sigma = 20\,{\rm km\,s}^{-1}$ , $\alpha = 0$ and  $R_{\perp}= 0$. The observational values of $\dot{P}_b$ used for comparison, together with their references, are listed in Table~\ref{tab:binary}. For consistency, the theoretical curves in Fig.~\ref{fig:5} are calculated using the fiducial component masses and other binary and cluster parameters adopted throughout this work, rather than system-specific parameters for individual pulsars. Thus, Fig.~\ref{fig:5} is intended as an illustrative comparison of the relative contributions to $\dot{P}_b$, rather than as a detailed fit to each observed binary. The upper panel ($\beta = \pi/2$) displays three classes of contributions: the GW driven decay $\dot{P}_b^{\rm GW}$ (dotted lines) for eccentricities $e = 0.3, 0.6, 0.8, 0.9$, systematically enhanced by increasing eccentricity; for the DF term $\dot{P}_b^{\rm DF}$ (solid lines) and the cluster-potential contribution $\dot{P}_b^{\rm GC}$ (dashed lines), both without a central IMBH ($m_{\rm BH} = 0$) for radial distances $r'=0.05, 0.3, 1.0\,{\rm pc}$. The eccentricity dependence displayed in Fig. \ref{fig:5} applies only to the GW contribution; all DF curves are calculated using the initially circular-orbit approximation described in Section~\ref{Perturbative}. These curves therefore serve as a reference for assessing the potential scale of DF, rather than as quantitative predictions for eccentric systems. For highly eccentric binaries, both the orbit-averaged DF contribution and the validity of the independent-wake approximation may differ from their circular-orbit counterparts, owing to the variation of the orbital separation and velocities over an orbit. Extensions of the DF treatment to eccentric binaries have recently been considered for gaseous media \citep{2024MNRAS.530.1151B,2024ApJ...974..216O}, where the circular DF solution has been generalized to eccentric Keplerian orbits and the resulting orbital evolution has been shown to differ qualitatively from the circular case. Such an analysis is not pursued here.

When the observational data lie within the range covered by theoretical curves, this indicates that the DF mechanism is a viable candidate for explaining the data in certain regimes, though it does not uniquely identify the DF effect as the dominant physical origin. Conversely, when data lie above the model-predicted range, the DF contribution alone is insufficient to account for the observed value. Further, Equation \eqref{eq:Pbtabr} approximates the observed orbital-period derivative as the sum of the GW, cluster-potential, and DF contributions, whereas Fig. \ref{fig:5} compares their absolute magnitudes with that of the measured derivative. This comparison is useful for assessing the characteristic scale of each effect, but it does not account for possible cancellations between contributions of opposite sign. We plot the observed orbital period derivatives, $\dot{P}_{\rm b}^{\rm obs}$, as star markers, with red and blue indicating positive and negative values, respectively, to distinguish their signs when comparing the physical contributions. Within the cluster region considered here, both the DF contribution, $\dot{P}_{b}^{\rm DF}$, and the GW contribution, $\dot{P}_{b}^{\rm GW}$, are negative, whereas the cluster-potential contribution, $\dot{P}_{b}^{\rm GC}$, can have either sign. One can see that the observed data points lie well below $\dot{P}_b^{\rm GW}$ at short periods  ($P_b \lesssim 1\,{\rm d}$) for large eccentricities. At intermediate to long periods ($P_b \gtrsim 1\,{\rm d}$), the observational values are not covered by $\dot{P}_b^{\rm GC}$ for binaries at $r'=0.05, 0.3, 1.0\,{\rm pc}$, suggesting that cluster-potential acceleration term in the case $m_{\rm BH} = 0$ is insufficient to account for all the observational data. Although the model predicted $\dot{P}_{b}^{\rm DF}$ covers all data points, it cannot account for the positive values of the observed $\dot{P}_{b}^{\rm obs}$.

The lower panel ($\beta = \pi/4$) examines the effect of central IMBHs with masses $m_{\rm BH} =10^2, 10^3, 10^4$.  For $m_{\rm BH}\gtrsim 10^3$, $\dot{P}_b^{\rm GC}$ rises dramatically, exceeding the observational values across the entire orbital-period range and dominating over $\dot{P}_b^{\rm DF}$.  Under the three component approximation, a positive observed orbital-period derivative ($\dot{P}_{b}^{\rm obs}>0$) requires a positive cluster-potential contribution that exceeds the combined magnitude of the two negative contributions. A negative observed derivative ($\dot{P}_{b}^{\rm obs}<0$) , by contrast, does not uniquely identify the dominant mechanism. The dominant contribution therefore remains ambiguous for pulsar J1748-2446ae, whereas the positive derivative of pulsar J1748-2446M indicates that the cluster-potential contribution dominates. PSR~J1748--2446M therefore requires a positive contribution from the cluster potential to its observed period derivative. More generally, for binaries with large positive observed orbital-period derivatives and low eccentricities, such as the nearly circular system PSR~J1748--2446M \citep{2005Sci...307..892R}, the most plausible interpretation is a substantial line-of-sight acceleration produced by the cluster potential. Within our simplified signed-contribution model, reproducing the positive period derivative of PSR~J1748--2446M requires a sufficiently large line-of-sight acceleration, corresponding to a central mass concentration of order $10^{3}\,M_\odot$. We emphasize, however, that this is an illustrative, model-dependent scale rather than a model-independent lower limit on the mass of an intermediate-mass black hole. A particular IMBH mass cannot be inferred robustly from the fiducial curves alone. A comparable central concentration could also be provided by a centrally concentrated population of dark stellar remnants, as demonstrated in related cluster-timing studies \citep[e.g., for NGC~6624]{2018MNRAS.473.4832G}. Pulsar timing alone therefore cannot distinguish between an IMBH and these alternative mass distributions.

Combining these results, the DF effect is most observationally relevant for binaries with the following characteristics: (1)Location: situated within the central region of compact globular clusters, where the scale $r' \lesssim 1$~pc and the central density $\rho_c \gtrsim 10^5\, M_{\odot}$~pc$^{-3}$, as exemplified by Terzan~5; (2) Orbital period: wide binaries with $P_b \gtrsim 1$~day, for which the DF contribution becomes more prominent relative to gravitational radiation and cluster-potential contribution. 

\begin{table}[htbp]
\centering
\caption{Binary pulsars in Terzan 5 with measured orbital period and orbital period derivative.}
\begin{tabular}{llll}
\toprule
PSR & $P_b$ (days) & $\dot{P}_b$ ($10^{-12}$ s s$^{-1}$) & Ref. \\
\midrule
J1748-2446I & 1.30 & -3.00 & 1 \\
J1748-2446J & 1.10 & -1.30 & 1 \\
J1748-2446M & 0.44 & 5.20 & 1 \\
J1748-2446N & 0.39 & 2.00 & 1 \\
J1748-2446O & 0.260 & -1.50 & 1 \\
J1748-2446U & 3.60 & 29.00 & 1 \\
J1748-2446V & 0.50 & -2.20 & 1 \\
J1748-2446W & 4.90 & 9.30 & 1 \\
J1748-2446X & 5.00 & 7.40 & 1 \\
J1748-2446Y & 1.20 & 6.40 & 1 \\
J1748-2446Z & 3.50 & -11.00 & 1 \\
J1748-2446ae & 0.17 & -2.80 & 1 \\
J1748-2446ai & 0.85 & 3.80 & 1 \\
J1748-2446ao & 57.56 & 165(9) & 2 \\
J1748-2446ap & 21.39 & 130(21) & 2 \\
J1748-2446au & 5.98 & $-16(1)$ & 2 \\
J1748-2446av & 3.38& $-10(2)$ & 2 \\
J1748-2446aw & 0.73 & 5.92(2) & 2 \\
J1748-2446ax & 30.21 & $-13(9)$ & 2 \\
\bottomrule
\end{tabular}
\vspace{2mm}
\footnotesize
\textbf{References.} (1) \cite{2017ApJ...845..148P}\\
 (2) \cite{2024A&A...686A.166P}
\label{tab:binary}
\end{table}

\section{Discussions and Conclusions}

In this work, we study the DF effect of the stellar background in a GC on binary pulsars, as well as the manifestation of this effect in $\dot{P}_b^{\rm obs}$. Here, we first discuss the physical justification of the assumptions adopted in this work. (1) In GCs, the mean free path of a  background star is much larger than the binary system size, thus the background medium can be treated as collisionless; (2) for the system, the strong encounter radius $b_{90} \sim GM/v^2$ is much smaller than the typical interparticle separation, so the cumulative effect of many weak scatterings is more important;  (3) the transversal dimension of the wake $L=G M/ \sigma ^2$ ($\sim 10^{-5}~{\rm pc}$ ) is much smaller than the local density scale height ($\gtrsim 0.2~{\rm pc}$ for Terzan 5), i.e.  $L \ll \rho_{\star}/\nabla \rho_{\star}$, thus the background stellar distribution can be treated as locally homogeneous and isotropic; (4) in the core of a relaxed GC, the velocity distribution is approximately isotropic and Maxwellian \citep{2012A&A...539A..65Z}, which is a good approximation for old, dynamically evolved clusters.  (5) For full suppression of the component-companion wake interaction, the characteristic size $L$ shall satisfy $L\ll r_0$,  which yields the following constraint \citep{1990ApJ...359..427B,2015PhRvD..92l3530P}: 
\begin{equation}
P_b\gg \frac{G m_i}{\sigma ^{3}}\sim 267.5 (\frac{m_i}{1.4\, M_{\odot}})(\frac{20 {\rm \, km/s}}{\sigma})^3 \, {\rm day}.
\label{eq:effective period}
\end{equation}
The criterion in Eq.~(\ref{eq:effective period}) ensures complete suppression of cross-wake interactions; failure to satisfy it does not, by itself, invalidate the independent-wake approximation, but leaves its accuracy uncertain. Since most GC binary pulsars do not satisfy this criterion, we adopt the assumption that cross-wake effects remain secondary as a working hypothesis rather than an established result for collisionless stellar systems. Studies of binaries in gaseous media find that the drag associated with the companion's wake introduces a correction of order $10$--$15\%$ relative to the direct drag \citep{2018PDU....19....1C}. In that setting, the companion's wake exerts a forward pull that partially offsets the drag from each component's own wake. These results motivate our working assumption and provide a useful benchmark, but the magnitude of the correction cannot be directly extrapolated to a collisionless stellar background. A rigorous treatment in this regime remains an open theoretical problem, and we therefore cannot assign a comparable quantitative uncertainty to our predictions. Our estimates of $\dot{P}_b^{\rm DF}$ should accordingly be interpreted as conditional on neglecting cross-wake interactions. They serve to identify parameter regimes in which DF may be observationally significant relative to GW radiation and cluster acceleration, under the adopted assumptions.

We summarize our main results as follows. Our analysis reveals the relative importance of intrinsic binary evolution and environmental perturbations in shaping the observed $\dot{P}_b$ of GC binary pulsars. Under the adopted assumptions, GW emission term may be significant at very short orbital periods ($P_b \lesssim 1\,{\rm d}$), whereas DF term can become important at longer periods ($P_b \gtrsim 1\,{\rm d}$), depending on the binary and cluster parameters. Within the cluster model considered here, the predicted magnitude of $\dot{P}_b^{\rm DF}$ decreases monotonically with distance from the cluster core. By contrast, a central IMBH can substantially enhance the cluster-potential contribution in the inner regions, where its magnitude may exceed that of DF. Comparison with the observational data suggests that large positive orbital-period derivatives in low-eccentricity, short-period binaries require a positive cluster-potential contribution. A central IMBH or a centrally concentrated population of stellar-mass compact remnants may provide the additional acceleration, but the comparison of individual magnitudes alone does not uniquely establish either interpretation. At longer periods, the predicted DF contribution can be observationally significant alongside cluster-potential acceleration. This conclusion remains conditional on the circular-orbit and independent-wake assumptions. High precision measurements of $\dot{P}_b$, combined with orbital parameters and spatial information, may therefore help constrain the cluster potential and stellar density distribution, including possible central mass concentrations.


Given precise measurements of $\dot{P}_b^{\rm obs}$ for multiple pulsar binaries at known projected positions within a GC, one may constrain the cluster's structural parameters ($\rho_c$, $r_c$) and central IMBH mass $M_{\rm BH}$ through Bayesian inference. After subtracting the predicted GW contributions, the residual environmental signal $\dot{P}_b^{\rm env} = \dot{P}_b^{\rm obs} - \dot{P}_b^{\rm GW}$ encodes information about the cluster potential and local density profile. By fitting theoretical predictions for $\dot{P}_b^{\rm GC}(r';\rho_c, r_c, M_{\rm BH})$ and  $\dot{P}_b^{\rm DF}(r';\rho_c, r_c, M_{\rm BH})$ to the observed spatial distribution of $\dot{P}_b^{\rm env}$ using Markov Chain Monte Carlo sampling, one can derive posterior distributions for the cluster parameters. An IMBH would produce distinctive signatures: directly enhanced $|\dot{P}_b^{\rm GC}|$ and indirectly elevated $|\dot{P}_b^{\rm DF}|$, for binaries within its influence radius. Such measurements would transform pulsar binaries into precision probes of the gravitational potential and stellar density distribution in the densest stellar environments. Establishing the detectability of the DF contribution and robustly constraining the cluster potential, stellar density profile, and possible central IMBH mass require a joint analysis that accounts for the sign of each contribution, observational uncertainties, and unresolved modelling uncertainties.


\begin{acknowledgments}
We would like to thank the referee for comments that led to a significant improvement of this paper. This work is supported by National Natural Science Foundation of China under grant Nos. 11803009 and 11603009, and by the Natural Science Foundation of Fujian Province under grant Nos. 2026J001803 and 2023J01806.
\end{acknowledgments}




\bibliography{ms_gcdf}{}

\begin{thebibliography}{}
\expandafter\ifx\csname natexlab\endcsname\relax\def\natexlab#1{#1}\fi
\providecommand{\url}[1]{\href{#1}{#1}}
\providecommand{\dodoi}[1]{doi:~\href{http://doi.org/#1}{\nolinkurl{#1}}}
\providecommand{\doeprint}[1]{\href{http://ascl.net/#1}{\nolinkurl{http://ascl.net/#1}}}
\providecommand{\doarXiv}[1]{\href{https://arxiv.org/abs/#1}{\nolinkurl{https://arxiv.org/abs/#1}}}

\bibitem[Chandrasekhar(1943)]{1943ApJ....97..255C} Chandrasekhar, S.\ 1943, \apj, 97, 255. \dodoi{10.1086/144517}

\bibitem[Binney \& Tremaine(1987)]{1987gady.book.....B} Binney, J. \& Tremaine, S.\ 1987. 

\bibitem[Xie(2023)]{2023Ap&SS.368...51X} Xie, Y.\ 2023, \apss, 368, 6, 51. \dodoi{10.1007/s10509-023-04208-z}

\bibitem[Lorimer \& Kramer(2012)]{2012hpa..book.....L} Lorimer, D.~R. \& Kramer, M.\ 2012.

\bibitem[Peters(1964)]{1964PhRv..136.1224P} Peters, P.~C.\ 1964, Physical Review, 136, 4B, 1224. \dodoi{10.1103/PhysRev.136.B1224}

\bibitem[Phinney(1992)]{1992RSPTA.341...39P} Phinney, E.~S.\ 1992, Philosophical Transactions of the Royal Society of London Series A, 341, 1660, 39. \dodoi{10.1098/rsta.1992.0084}

\bibitem[Ransom et al.(2005)]{2005Sci...307..892R} Ransom, S.~M., Hessels, J.~W.~T., Stairs, I.~H., et al.\ 2005, Science, 307, 5711, 892. \dodoi{10.1126/science.1108632}

\bibitem[Chandrasekhar(1949)]{1949RvMP...21..383C} Chandrasekhar, S.\ 1949, Reviews of Modern Physics, 21, 3, 383.  \dodoi{10.1103/RevModPhys.21.383}

\bibitem[Pani(2015)]{2015PhRvD..92l3530P} Pani, P.\ 2015, \prd, 92, 12, 123530. \dodoi{10.1103/PhysRevD.92.123530}

\bibitem[Poisson \& Will(2014)]{2014grav.book.....P} Poisson, E. \& Will, C.~M.\ 2014. 

\bibitem[Caputo et al.(2018)]{2018PDU....19....1C} Caputo, A., Zavala, J., \& Blas, D.\ 2018, Physics of the Dark Universe, 19, 1. \dodoi{10.1016/j.dark.2017.10.005}

\bibitem[Just et al.(2011)]{2011MNRAS.411..653J} Just, A., Khan, F.~M., Berczik, P., et al.\ 2011, \mnras, 411, 1, 653. \dodoi{10.1111/j.1365-2966.2010.17711.x}

\bibitem[King(1962)]{1962AJ.....67..471K} King, I.\ 1962, \aj, 67, 471. \dodoi{10.1086/108756}

\bibitem[Baumgardt et al.(2004a)]{2004ApJ...613.1133B} Baumgardt, H., Makino, J., \& Ebisuzaki, T.\ 2004, \apj, 613, 2, 1133. \dodoi{10.1086/423298}

\bibitem[Baumgardt et al.(2004b)]{2004ApJ...613.1143B} Baumgardt, H., Makino, J., \& Ebisuzaki, T.\ 2004, \apj, 613, 2, 1143. \dodoi{10.1086/423299}

\bibitem[Harris(1996)]{1996AJ....112.1487H} Harris, W.~E.\ 1996, \aj, 112, 1487. \dodoi{10.1086/118116}

\bibitem[Prager et al.(2017)]{2017ApJ...845..148P} Prager, B.~J., Ransom, S.~M., Freire, P.~C.~C., et al.\ 2017, \apj, 845, 2, 148. \dodoi{10.3847/1538-4357/aa7ed7}

\bibitem[Padmanabh et al.(2024)]{2024A&A...686A.166P} Padmanabh, P.~V., Ransom, S.~M., Freire, P.~C.~C., et al.\ 2024, \aap, 686, A166. \dodoi{10.1051/0004-6361/202449303}

\bibitem[Zocchi et al.(2012)]{2012A&A...539A..65Z} Zocchi, A., Bertin, G., \& Varri, A.~L.\ 2012, \aap, 539, A65. \dodoi{10.1051/0004-6361/201117977}

\bibitem[Bekenstein \& Zamir(1990)]{1990ApJ...359..427B} Bekenstein, J.~D. \& Zamir, R.\ 1990, \apj, 359, 427. \dodoi{10.1086/169075}

\bibitem[Wang \& Xie(2021)]{2021RAA....21..270W} Wang, L.-C. \& Xie, Y.\ 2021, Research in Astronomy and Astrophysics, 21, 11, 270. \dodoi{10.1088/1674-4527/21/11/270}


\bibitem[Xie et al.(2024)]{2024MNRAS.527.7743X} Xie, Y., Yin, D., Wang, L., et al.\ 2024, \mnras, 527, 3, 7743. \dodoi{10.1093/mnras/stad3598}

\bibitem[Aceves \& Colosimo(2007)]{2007AmJPh..75..139A} Aceves, H. \& Colosimo, M.\ 2007, American Journal of Physics, 75, 2, 139. \dodoi{10.1119/1.2388968}

\bibitem[Buehler et al.(2024)]{2024MNRAS.530.1151B} Buehler, R., Kolyada, R., \& Desjacques, V.\ 2024, \mnras, 530, 1, 1151. \dodoi{10.1093/mnras/stae574}

\bibitem[O'Neill et al.(2024)]{2024ApJ...974..216O} O'Neill, D., D'Orazio, D.~J., Samsing, J., et al.\ 2024, \apj, 974, 2, 216. \dodoi{10.3847/1538-4357/ad7250}

\bibitem[Shklovskii(1970)]{1970SvA....13..562S} Shklovskii, I.~S.\ 1970, \sovast, 13, 562. 
\bibitem[Reardon et al.(2021)]{2021MNRAS.507.2137R} Reardon, D.~J., Shannon, R.~M., Cameron, A.~D., et al.\ 2021, \mnras, 507, 2, 2137. \dodoi{10.1093/mnras/stab1990}
\bibitem[Petts et al.(2015)]{2015MNRAS.454.3778P} Petts, J.~A., Gualandris, A., \& Read, J.~I.\ 2015, Monthly Notices of the Royal Astronomical Society, 454, 3778. \dodoi{10.1093/mnras/stv2235}
\bibitem[Gieles et al.(2018)]{2018MNRAS.473.4832G} Gieles, M., Balbinot, E., Yaaqib, R.~I.~S.~M., et al.\ 2018, Mass models of NGC 6624 without an intermediate-mass black hole, \mnras, 473, 4, 4832. \dodoi{10.1093/mnras/stx2694}


\end{thebibliography}
\bibliographystyle{aasjournalv7}

\appendix
\section{The Coulomb Logarithm under Different \lowercase{\(b_{\min}\)} Prescriptions}
\label{app:different prescriptions}

The use of $v_c^2$ (this work) rather than $2\sigma^2+v_c^2$ \citep{2011MNRAS.411..653J} in the expression for $b_{\min}$ follows the prescription of \cite{2015MNRAS.454.3778P}.
This choice is motivated by the standard Chandrasekhar treatment of an isotropic background, in which the net drag depends only on stars moving more slowly than the perturber when the Coulomb logarithm is taken to be independent of the individual background-star velocities. We therefore use $v_c$ as an approximate characteristic relative speed in estimating $b_{\min}$. This is a modeling approximation, not a strict upper limit on encounter speeds or a unique consequence of a Maxwellian velocity distribution.

\begin{figure}
    \centering
    \includegraphics[width=0.5\linewidth]{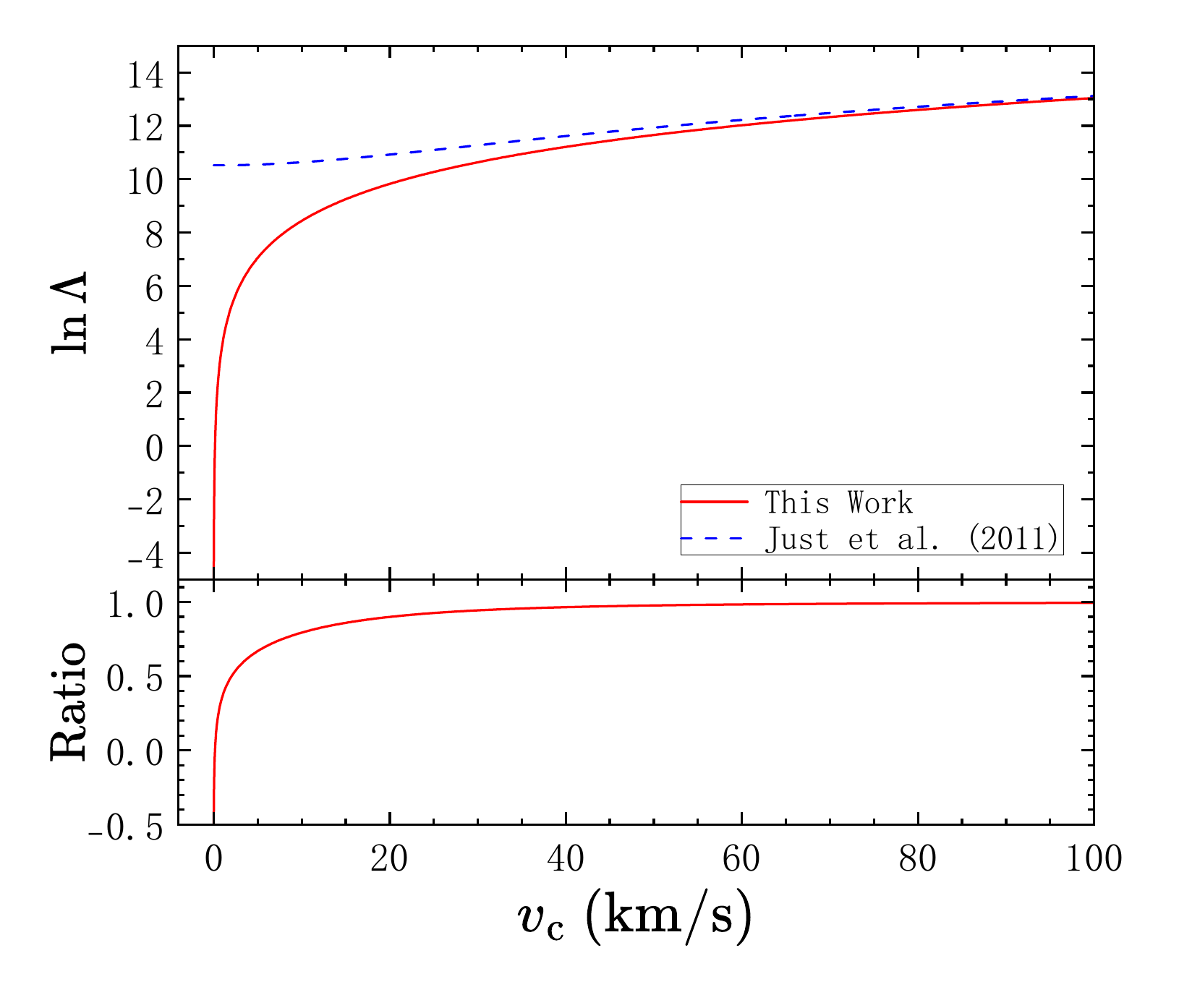}
    \caption{Comparison of the Coulomb logarithm \(\ln\Lambda = \ln(b_{\max}/b_{\min})\) as a function of the centre-of-mass velocity \(v_c\). We adopt $\sigma = 20\ \mathrm{km\,s^{-1}}$ and $r' = 0.1\ \mathrm{pc}$. The dashed blue line shows the prescription of Just et al.~(2011) with \(v_{\rm typ}^2 = 2\sigma^2 + v_c^2\), which remains approximately constant at low velocities. The solid red line shows our adopted prescription with \(v_{\rm typ}^2 = v_c^2\), which decreases rapidly and becomes negative at very low velocities. The bottom panel shows the ratio of our \(\ln\Lambda\) to that of Just et al.~(2011). }
    \label{fig:6}
\end{figure}

Fig.~\ref{fig:6} compares the Coulomb logarithm, $\ln\Lambda=\ln(b_{\max}/b_{\min})$, obtained with the two prescriptions for $v_{\rm typ}$ in $b_{\min}=GM/v_{\rm typ}^2$. The dashed blue curve uses $v_{\rm typ}^2=2\sigma^2+v_c^2$ \citep{2011MNRAS.411..653J}, whereas the solid red curve uses our adopted prescription, $v_{\rm typ}^2=v_c^2$. The lower panel shows their ratio, $\ln\Lambda_{\rm this\,work}/\ln\Lambda_{\rm Just}$. For the parameters shown, the \citet{2011MNRAS.411..653J} prescription gives an approximately constant $\ln\Lambda\simeq10.5$ at low $v_c$, because the dispersion term dominates $v_{\rm typ}$. In contrast, our unmodified prescription gives $\ln\Lambda<0$ at $v_c\lesssim0.2~\mathrm{km\,s^{-1}}$, where $b_{\min}>b_{\max}$. In this regime, the weak-scattering interval assumed in the Coulomb logarithm approximation no longer exists. This signals the breakdown of the adopted approximation; it does not imply that encounters or the physical drag vanish. Formally extending the expression to $\ln\Lambda<0$ reverses the sign of the nominal drag coefficient. The positive low-velocity branch of the DF contribution in Fig.~\ref{fig:2}, obtained from this unmodified expression, is therefore an extrapolation artifact rather than a physical prediction of the model.

We take the physically consistent approach of setting the DF force to zero when \(b_{\min} \ge b_{\max}\) (i.e., when \(\ln\Lambda \le 0\)). This ensures that unphysical positive drag is not introduced in the extreme low-velocity limit. We have verified that this modification only affects the dynamics in the deep low-velocity regime (\(v_c \lesssim 0.2\ \mathrm{km\ s^{-1}}\), corresponding to the very centre of the core where \(b_{\min}\) diverges), and does not alter the main astrophysically relevant results presented in the main text.

\begin{figure}
    \centering
    \includegraphics[width=0.7\linewidth]{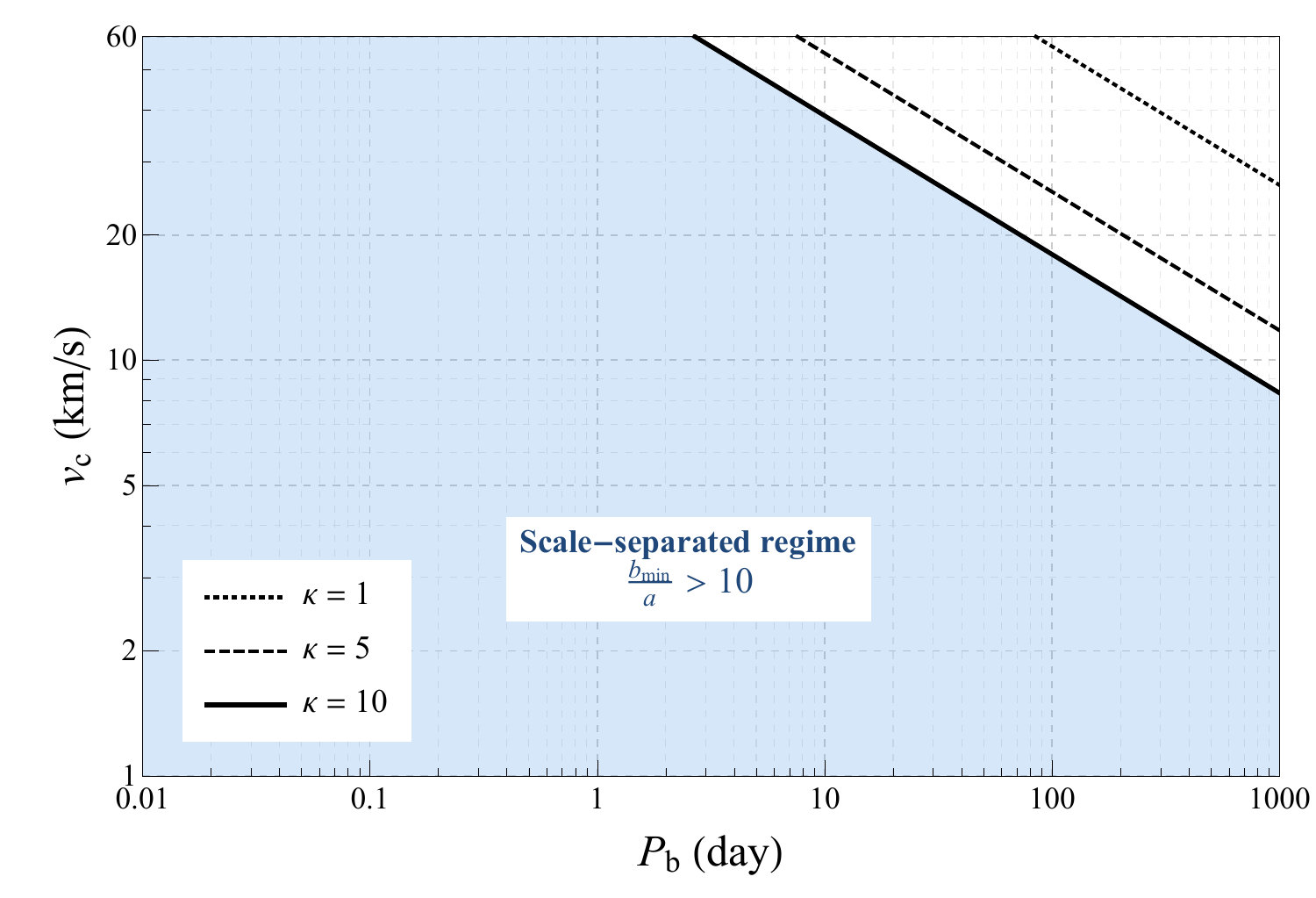}
    \caption{Scale separation between the adopted minimum impact parameter $b_{\min}=GM/v_c^2$ and the binary semimajor axis $a$ in the $(P_b,v_c)$ plane, for a total binary mass of $M=1.9\,M_\odot$. Here $P_b$ is the orbital period and $v_c$ is the characteristic speed used to evaluate $b_{\min}$. The dotted, dashed, and solid lines mark $b_{\min}/a=\kappa$ for $\kappa=1$, $5$, and $10$, respectively. The condition $b_{\min}/a>\kappa$ is satisfied below the corresponding line. The shaded region below the solid line therefore identifies where $b_{\min}>10a$. }
    \label{fig:scale_separation}
\end{figure}

\section{Range of validity of the minimum-impact-parameter prescription}
\label{app:cutoff_validity}

The use of $b_{\min}=GM/v_c^2$ as the minimum impact parameter is motivated by treating the binary as a single gravitating mass in encounters near the cutoff. This treatment requires the encounter scale to be much larger than the size of the binary, so that the two components are not resolved. To assess this scale separation, we compare $b_{\min}$ with the semimajor axis $a$ of the relative orbit and impose $b_{\min}/a>\kappa$, where $\kappa$ is a dimensionless threshold. Here $M$ is the total binary mass, $G$ is the gravitational constant, and $v_c$ is the characteristic speed entering the cutoff prescription.

Using Kepler's third law, $a=(GMP_b^2/4\pi^2)^{1/3}$, where $P_b$ is the orbital period, we obtain
\begin{equation}
    \frac{b_{\min}}{a}
    = \left(\frac{2\pi GM}{P_b v_c^3}\right)^{2/3}.
    \label{eq:cutoff_to_semimajor_axis}
\end{equation}
The condition $b_{\min}/a>\kappa$ is therefore equivalent to
\begin{equation}
    P_b < P_{\rm crit}
    \equiv \frac{2\pi GM}{\kappa^{3/2}v_c^3}
    \simeq 72.5\,\mathrm{day}
    \left(\frac{\kappa}{10}\right)^{-3/2}
    \left(\frac{M}{1.9\,M_\odot}\right)
    \left(\frac{v_c}{20\,\mathrm{km\,s^{-1}}}\right)^{-3}.
    \label{eq:critical_orbital_period}
\end{equation}
At fixed mass, the scale separation decreases with increasing orbital period or characteristic speed. In particular, doubling $v_c$ reduces $P_{\rm crit}$ by a factor of eight.

Fig.~\ref{fig:scale_separation} shows the boundaries $b_{\min}/a=\kappa$ for $\kappa=1$, $5$, and $10$ in the $(P_b,v_c)$ plane at $M=1.9\,M_\odot$. The condition $b_{\min}/a>\kappa$ is satisfied below the corresponding curve, and the shaded region marks $b_{\min}/a>10$. We adopt $\kappa=10$ as a benchmark for one order of magnitude of scale separation, not as a quantitative bound on the error of the approximation. For example, at $v_c=20\,\mathrm{km\,s^{-1}}$, $b_{\min}/a\simeq 37.5$ at $P_b=10\,\mathrm{day}$ but falls to $\simeq 1.7$ at $P_b=1000\,\mathrm{day}$. At the latter period, increasing the speed to $40\,\mathrm{km\,s^{-1}}$ reduces the ratio to $\simeq 0.43$. Thus, the scale-separation argument does not justify the cutoff prescription across the full period range shown in the orbital-period plots.

For the observed Terzan~5 binary pulsars listed in Table~\ref{tab:binary}, the longest orbital period is $57.56\,\mathrm{day}$. With the adopted representative mass $M=1.9\,M_\odot$ and speed $v_c=20\,\mathrm{km\,s^{-1}}$, this period is below $P_{\rm crit}\simeq 72.5\,\mathrm{day}$ for $\kappa=10$ and gives $b_{\min}/a\simeq 11.6$. Since $b_{\min}/a$ decreases monotonically with $P_b$ at fixed $M$ and $v_c$, all systems in Table~\ref{tab:binary} satisfy $b_{\min}/a>10$ under these assumptions. The scale-separation check therefore supports the use of this cutoff for the observed sample, including its longest period system.

\section{The Threshold Speed}
\label{app:threshold speed}
\begin{figure}
    \centering
    \includegraphics[width=0.5\linewidth]{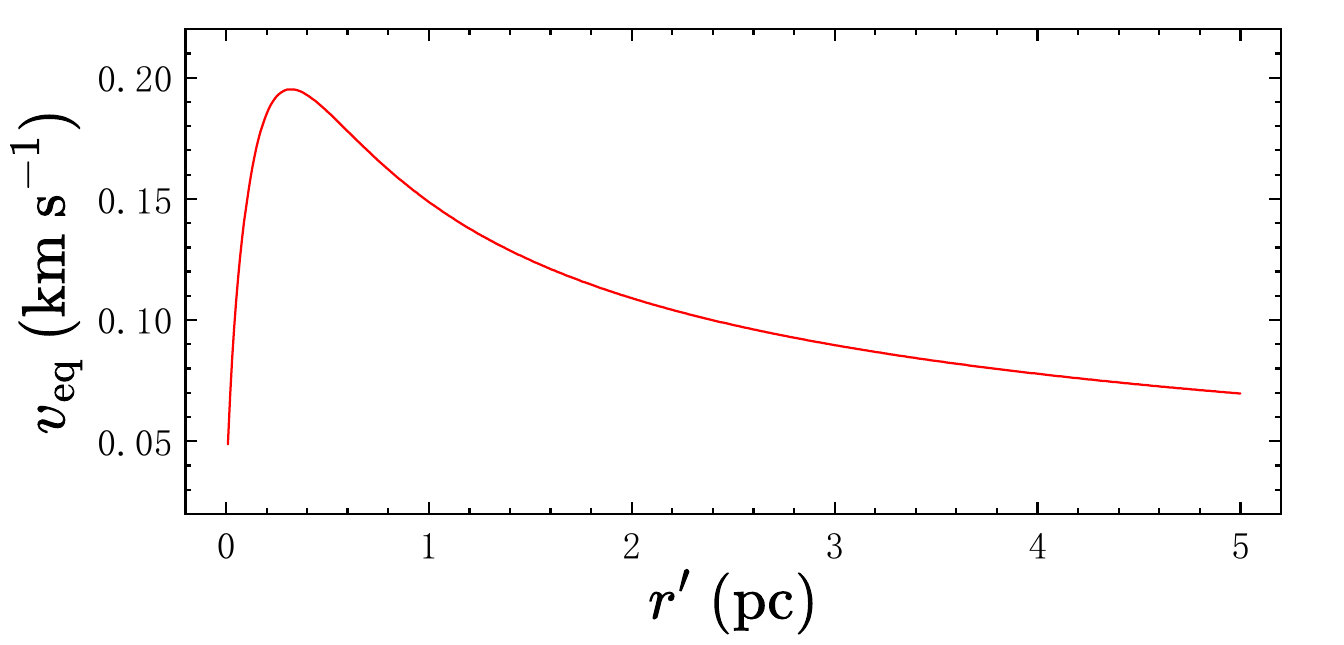}
    \caption{Equilibrium velocity $v_{\rm eq}$ as a function of radius $r'$ obtained by solving the governing equation with the Coulomb logarithm set to $\ln\Lambda=0$ (i.e.\ $b_{\rm max}=b_{\rm min}$). The velocity dispersion is fixed at $\sigma=20\,{\rm km\,s^{-1}}$. The curve rises steeply from small radii, reaches a maximum of $v_{\rm eq}\simeq0.20\,{\rm km\,s^{-1}}$ at $r'\simeq0.3\,{\rm pc}$, and then declines gradually. }
    \label{fig:equilibrium velocity}
\end{figure}

The Coulomb logarithm treatment of DF integrates encounters over $b_{\min}\leq b\leq b_{\max}$, where $b_{\min}$ is the strong-deflection scale and $b_{\max}$ is the maximum encounter scale. This treatment requires $b_{\max}>b_{\min}$, an ordering that can fail at sufficiently low velocities. For the adopted cutoff prescriptions, the threshold speed $v_{\rm eq}$ is defined by $b_{\max}=b_{\min}$, or $\ln\Lambda=0$. Below this threshold, the formal Coulomb logarithm becomes negative, indicating that the prescription is no longer physically applicable.

In the Appendix, we solve the governing equation at $\ln\Lambda=0$ and obtain a finite, well-defined $v_{\rm eq}$, as shown in Fig.~\ref{fig:equilibrium velocity}. One can see that, $v_{\rm eq}$ peaks at $\simeq0.20~\mathrm{km\,s^{-1}}$ near $r'\simeq0.3~\mathrm{pc}$ and decreases gradually at larger radii. The velocities considered in our analysis satisfy $v_{\rm c}>v_{\rm eq}$ throughout the region of interest.



\end{document}